\documentclass{egpubl}
\usepackage{eurovis2027}

\SpecialIssuePaper         

\CGFccby

\usepackage[T1]{fontenc}
\usepackage{dfadobe}  

\usepackage{cite}  
\BibtexOrBiblatex
\electronicVersion
\PrintedOrElectronic
\ifpdf \usepackage[pdftex]{graphicx} \pdfcompresslevel=9
\else \usepackage[dvips]{graphicx} \fi

\usepackage{egweblnk}
\usepackage{quoting}
\usepackage[table]{xcolor}

\title[Deviations From the Norm]%
      {Deviations From the Norm: Provoking Epistemological Clashes through Alternatively-Designed Museum Visual Fingerprints}

\author[M. Solen \& P. H. Bucci \& T. Munzner]
{\parbox{\textwidth}{\centering M. Solen$^{1}$\orcid{0000-0002-5191-5193}
        and P. H. Bucci$^{2}$\orcid{0000-0002-8646-7730}
        and T. Munzner$^{1}$\orcid{0000-0002-3294-3869}
        }
        \\
{\parbox{\textwidth}{\centering $^1$University of British Columbia, Computer Science Department\\
         $^2$University of British Columbia, Beaty Biodiversity Museum
       }
}
}

\begin{document}

\quotingsetup{vskip=-4pt}

\teaser{
    \includegraphics[width=\linewidth]{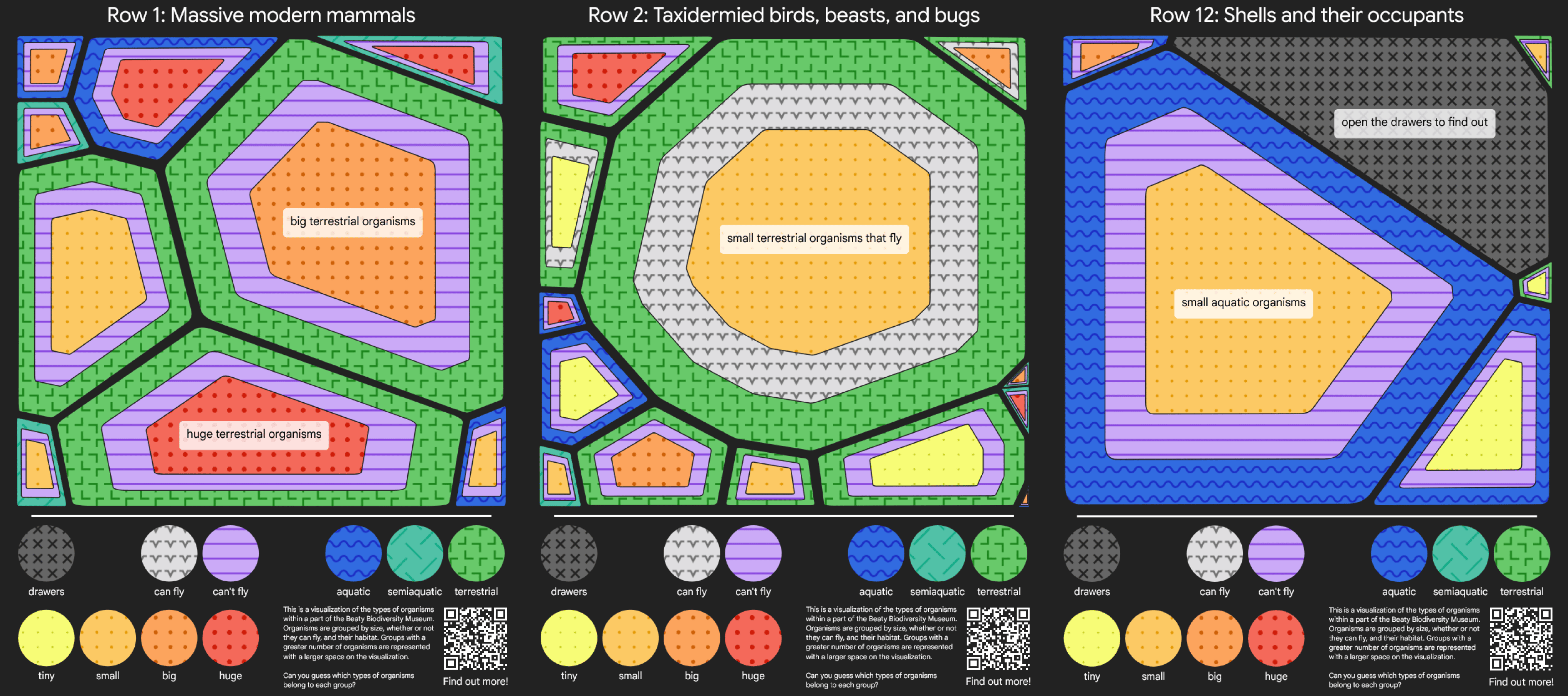}
    \centering
    \caption{Three example visual fingerprint posters including titles, fingerprints, and legends.}
\label{fig:teaser}
}

\maketitle
\begin{abstract}
Museums with large collections of physical objects can be overwhelming to navigate, especially without driving goals. The Beaty Biodiversity Museum (BBM) is one such museum with an archive of roughly two million plant and animal specimens, filling an underground area just larger than a hockey rink with fifty-two dark rows of closed cabinets. We sought to reduce visitor overwhelm and inspire curiosity through visual fingerprints that intentionally deviated from the BBM norms. These fingerprints featured a non-taxonomic dataset, space-filling and less perceptually-accurate encodings, a lack of specific intended takeaway, vibrant colours and patterns, and text containing wordplay and humour. We deployed the fingerprints on the museum floor, evaluated the fingerprints with visitors through a survey and with museum managers and floor staff (called interpreters) through a surveys and discussions. We found that most visitor respondents liked the fingerprints and found them interesting, and many reported using them as we had intended. However, manager, interpreter, and visitor responses differed significantly, with interpreters strongly disliking the design at first. We reflect on these differences in responses and argue that mold-breaking designs can be beneficial when designed well, but may require additional stakeholder interaction.


\end{abstract}  
\section{Introduction}

The Beaty Biodiversity Museum (BBM), located on the University of British Columbia (UBC) campus in Vancouver, Canada, acts as a public scientific archive using a plethora of mounted and preserved specimens, natural-looking taxidermy, meticulous illustrations, and rigorously-curated dioramas placed behind glass with didactic panels that use technical terminology and minimal colour. These exhibitions sit amongst rows of cabinets in a dark, climate-controlled underground environment. The museum's layout is a dense 52 rows, each containing about 26 cabinets, themselves containing drawers of preserved specimens, summing to over 1300 cabinets housing over twelve thousand specimens, photos, and diagrams that are visible to visitors, with millions more in accessioned and unaccessioned collections. Each row has a variety of exhibits embedded in the drawers and cabinets, usually constructed as specimens mounted on matboard with printed diagrams and scientific explanations. Each cabinet has a printed phylogenetic tree and representative photo of the kinds of specimens found behind the black cabinet doors. The BBM's design choices and layout arose from its beginnings as a way to amalgamate, preserve, and display a variety of UBC research collections, initially only for researchers and later, in 2010, also for the public. Despite a user group of public visitors with a broad interest in biodiversity, museum layout is targeted towards preserving the research collection, leaving limited space for exhibitions and displays.

Unlike visitors who are researchers, many public visitors do not have pre-existing questions that they are seeking to answer using the collection, and cannot directly access the stored specimens. To facilitate a positive visitor experience and support the museum's public pedagogical mandate, BBM staff provide multiple support mechanisms. Museum staff and volunteers spend significant time on the floor, giving tours, explaining exhibitions, and even bringing out specimens for visitors to touch. There are a small number of static supports like displays containing explanatory text and images, stand-alone exhibits and art pieces, and pointers to popular objects in the collections. The museum also invites exhibitions from artists and shows films and documentaries in its theatre room. Museum curators and exhibition designers are actively managing the collections and designing new ways to present them to visitors.

The first and third authors of this paper previously worked with BBM staff to design and deploy a stand-alone exhibit at the BBM from 2023 to 2026 \cite{solen2024delve}. As part of the evaluation of that exhibit, the first author spent many hours observing visitors in the BBM. During this time, she became familiar with the museum and how visitors used it. Her reflections on this experience, as well as visits to other collection-focused museums, led her to develop an idea for a novel way of representing museum collection data to further support collection exploration without changing the physical layout of the museum or the contents of the collections nor purchasing expensive technology: \textit{visual fingerprints}, which are compact, static, and interpretable \cite{chou2025visual} and represent the publicly-visible contents of the rows of cabinets and are deployed on available wall space using cheap-to-print posters.



With these visual fingerprints, we aimed to spark \textit{curiosity}. Litman and Spielberger define curiosity as ``\textit{a desire to acquire new knowledge and new sensory experience that motivates exploratory behavior}'' \cite{litman2003measuring}. Work in human-computer interaction (HCI) has shown that technology can act as a curiosity portal, providing an entryway into playful and real-world exploration \cite{kshirsagar26designing}. To this end, we intentionally design the fingerprints to epistemologically clash with the other components of the museum. We construct our own dataset based on aspects of the organisms on display that are visible to a non-domain expert visitor. We choose visual encodings that are space-filling, use odd shapes, and are less perceptually accurate than the standard bar charts and phylogenetic trees. We intentionally avoid describing any intended takeaways of the fingerprints, leaving interpretation up to visitors, thereby incorporating ambiguity of context \cite{gaver2003ambiguity}. We incorporate deeply-saturated and eye-catching colours and semantically meaningful patterns, and we added titles that use wordplay and humour. 

These design decisions reveal our deviating epistemology, or theory of knowledge and knowledge production. Visualization, along with much of science, has historically been rooted in normative positivist and post-positivist beliefs based on the idea of a single objective truth \cite{berret2024iceberg, akbaba2024entanglements}. However, alternative relativist stances such as the interpretivist, critical, and feminist have not gone unconsidered, with literature including D\"ork et al.'s critical infovis \cite{dork2013critical} and D'Ignazio and Klein's data feminism \cite{d2020data} being well-cited in visualization research. Epistemology can significant impact design choices and other outcomes of visualization research \cite{akbaba2024entanglements}; in this project, rather than aiming to align our designs with scientific perspectives of Linnaean taxonomy and evolution, we instead emphasize what non experts can materially observe in the museum and encourage individual interpretations.

We designed and deployed 54 of these fingerprints as posters in the museum, most of which were placed on an end of a row of cabinets to represent that row. We then conducted a survey study with BBM visitors to evaluate the fingerprints and assess visitor reactions to a this alternative visualization in a scientific setting. We further surveyed museum staff and volunteers for feedback, then discussed that feedback with them in depth, leading to updates to the posters and exhibition layout.

The contributions of this paper are the design of the data, visual fingerprints, and surrounding materials; the results of the visitor survey study; and reflections on reactions from stakeholders.

\section{Related Work}

We discuss literature on curiosity, visualizations in museums, and visual fingerprints.

\subsection{Curiosity in Psychology, HCI, and Visualization}

Psychology researchers have studied curiosity for many decades. They describe curiosity as both a personal trait and a temporary state driven by novelty or ambiguity \cite{wilson2024curiosity}. They describe multiple forms of curiosity including perceptual curiosity, an interest in new sensual experiences; diversive curiosity, the general interest in exploring unfamiliar topics; and specific curiosity, involving targeted exploration to resolve gaps and points of uncertainty in a familiar topic \cite{wilson2024curiosity}. We were inspired by this literature, as we were seeking to catch visitor attention with perceptually interesting designs, encourage exploration of an unfamiliar visualization idiom and style, and trigger specific questions to resolve via ambiguity.

Curiosity has received some attention in HCI and visualization. Law et al. recognized curiosity as an important consideration for design, warranting a workshop to expand on the idea in 2017 \cite{law2017designing}. 
In visualization research, Brehmer and Munzner refer to curiosity in the \textit{enjoy} task of their 2013 task typology, describing it as casual encounters with visualizations where novelty stimulates curiosity \cite{brehmer2013multi}. However, this task is considered underspecified by others \cite{saket2016beyond}. HCI and visualization researchers have described how complexity \cite{windhager2024complexity} and ambiguity \cite{gaver2003ambiguity}, while often been framed as problems to avoid;
have potential to impress, attract, appeal, and support interpretation and reflection, all of which are related to our goals of curiosity. While curiosity and tools for sparking it have been mentioned and have the potential to be useful, they remain underexplored in visualization; we aim to explore it further.

\begin{figure*}
    \centering
    \includegraphics[width=\linewidth]{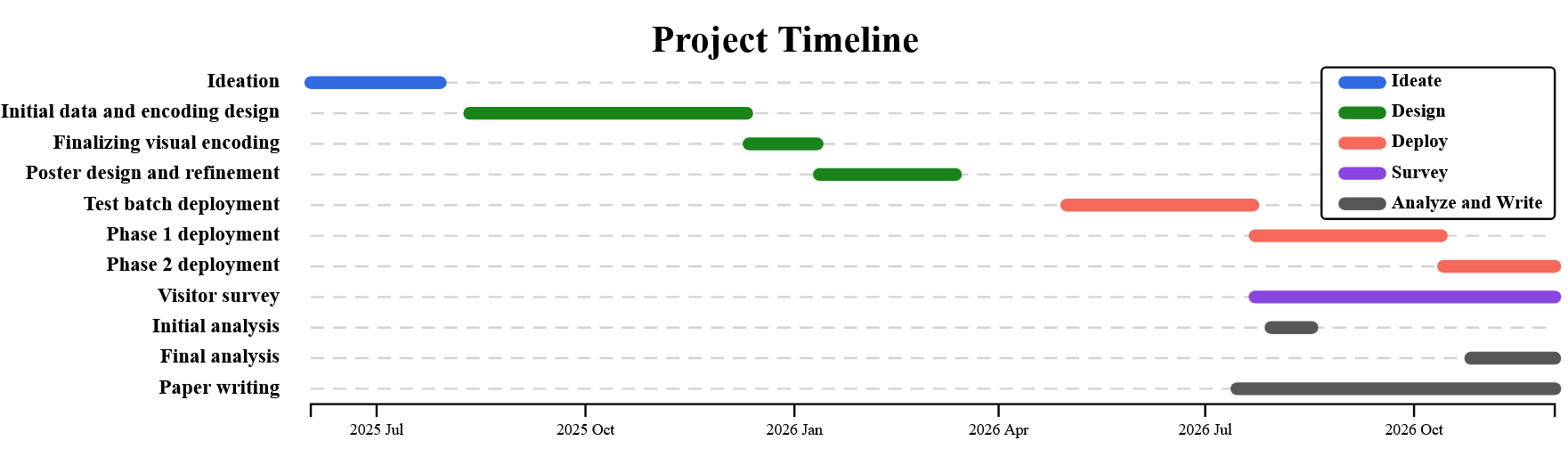}
    \caption{A Gantt chart showing the timeline of the project.}
    \label{fig:gantt}
\end{figure*}

\subsection{Museum Visualization}

Previous museum visualization work has focused on standalone exhibits, such as Sea of Genes \cite{dasu2020sea}, Living Liquid \cite{ma2012living}, EMDialog \cite{hinrichs2008emdialog}, DeepTree \cite{block2012deeptree}, DeLVE \cite{solen2024delve}, Data \& Me \cite{akbaba2026designing}, and Involv \cite{horn2009visualizing}. In all of these cases, the exhibits are interactive, have specific educational goals, rely on expensive kiosks, and exist in a single location in their respective museums. These goals differ from ours: static, encouraging broad exploration, cheap, and spread around the museum. Despite these differences, this previous work informs ours, for example by encouraging us not to assume visitor knowledge level, to attract attention using engagement tactics like colour, and to be aware of museum domain context and visitors.

Two of these standalone exhibits are particularly informative. Horn et al.'s Involv exhibit follows a normative scientific epistemology, but addresses a similar problem in that they attempt to visually categorize a biodiversity dataset \cite{horn2009visualizing}. They use a Voronoi treemap, similar to us, but they use the Linnaean taxonomy, while we intentionally deviate and use a less formal categorization. Akbaba et al.'s Data \& Me intentionally incorporates non-traditional \textit{visualization vibes}: aesthetic features of a design communicate how it is expected to be used and who it is expected to be used by \cite{morgenstern2025visualization}. They specifically instantiate playful, relatable, messy, and collaborative vibes rather than the precise, official, and technological vibes which are standard in many museums \cite{akbaba2026designing}. Their goal with this alternative vibe is to reframe the concept of data, encouraging the idea that data can come from anyone and anything, not just from official and precise measurement tools, and to facilitate speculation into what data is or can be. We follow their example of creating a design with a non-standard vibe, also employing artistic and aesthetic ideas and informal language to contrast with the scientific precision of current BBM displays.

\subsection{Visual Fingerprints}

Visual fingerprints have recently received attention from Chou and Schulz, who consolidate, define, and discuss existing work on the topic \cite{chou2025visual}. Most importantly for this work, they propose a set of properties that define visual fingerprints: they are compact, requiring little scanning to take them in; they are static; they are change-proportional, meaning that they are good for identifying differences between and within different datasets; and they are interpretable, in the sense of being meaningful and data-driven. These properties align with our goals, so we choose to design visual fingerprints. However, visual fingerprints have not been explicitly explored in museums, nor have non-standard visual fingerprints been explored. We seek to fill these gaps.

\section{Process}

Figure~\ref{fig:gantt} shows an overview of the project. The project began in June 2025, when the first author reached out to her existing BBM connections about the idea, providing a high-level pitch of the idea of using artistic visual fingerprints to inspire curiosity. She received buy-in that the project sounded interesting, and was provided with a museum staff contact, who became the second author. During early design ideation, the third author joined as well.

We ideated on and created the dataset and visual design simultaneously. Our initial data and design ideas were informed by talking to museum staff about alternative approaches to the collections, such as ``things that can eat you vs. things you can eat.'' We then made multiple data collection attempts and created design prototypes with different guiding principles, assessing the feasibility of manually collecting a dataset and the fit of early prototypes to project goals. Importantly, because we were intentionally seeking to deviate from the norm, the pre-existing museum database was not already encoded with categories which we could use, which we address further below.

We iteratively narrowed down on dataset format and visual encoding. Then, the first author collected the full dataset by hand and developed an initial prototype. We then iteratively, collectively refined the prototype before presenting it to museum managers, who provided very positive feedback that the design was both engaging and informative during hallway conversations and through emails, saying they found the visualization ``neat'', ``interesting'', ``illuminating'', and ``fascinating.''

The second author assembled and deployed the test batch of two posters: one on the first row of cabinets and one beside the Victorian Cabinet (VC). The VC is a large glass cabinet with many Victorian-era preserved specimens, including small and large taxidermied animals on ornate pedestals and eggs in century-old boxes. We then asked the museum managers to request and forward feedback from on-the-floor staff and volunteers. We received one request for more explanation of how to read the posters, which we addressed by adding explainers (see Figure ~\ref{fig:annotations}) to the poster beside the VC. In July 2026, the first and second authors assembled and deployed the remaining posters, as well as posters recruiting survey participants, beginning phase 1 of deployment.

Three weeks into phase 1 of deployment, we sent a survey to the museum managers and asked them to forward it to on-the-floor staff and volunteers. One week later, we analyzed the data from both surveys, finding, to our surprise, that the on-the-floor staff and volunteers were extremely negative about the designs, but that visitor survey respondents were more positive. 

To better understand these perspectives, we held a meeting with museum staff, including these on-the-floor staff and volunteers. In this meeting, we described the goal of the project, the reasoning behind our design choices, and the initial results. We then discussed some issues, namely a lack of communication with these staff and a lack of clarity in the posters, and decided to work collectively on improvements to the design. Immediately following that meeting, the first author created a survey and a collaborative document for museum staff to share their thoughts and ideas in, and sent it to museum managers to forward along. Based on the results of this feedback, we implemented changes in the form of annotations, the deployment of which began phase 2. We then analyzed the full data and wrote this manuscript.

\section{Design}

Since we designed the data and visual encoding simultaneously, we discuss them together. We then discuss the design of the materials surrounding the visual encodings on the posters and annotations.

\subsection{Data and Visual Encoding}

The BBM did not have a suitable dataset for this project. The museum database catalogues the research collection \textit{inside} the cabinets, but not the display collection. 
Further, this database catalogues only scientific attributes, including taxonomy, collection trip data, and measurements; these may not align with how a specimen might be understood by a layperson. Even existing online biodiversity databases have very limited data that might represent how a specimen is used or understood in daily life~\cite{GBIF, iNaturalist}.

To create an alternative design that could be understood by a layperson, we needed to develop and collect our own dataset. Existing visualizations for similar datasets and uses, such as the Involve exhibit's biodiversity Voronoi treemap \cite{horn2009visualizing}, were overly scientific and normative, so we needed to design a new visualization. Because we were designing both the dataset and the visual encodings to support a specific goal, we followed the concept-first design study methodology \cite{solen2024delve}.

\begin{figure*}
    \centering
    \includegraphics[width=0.8\linewidth]{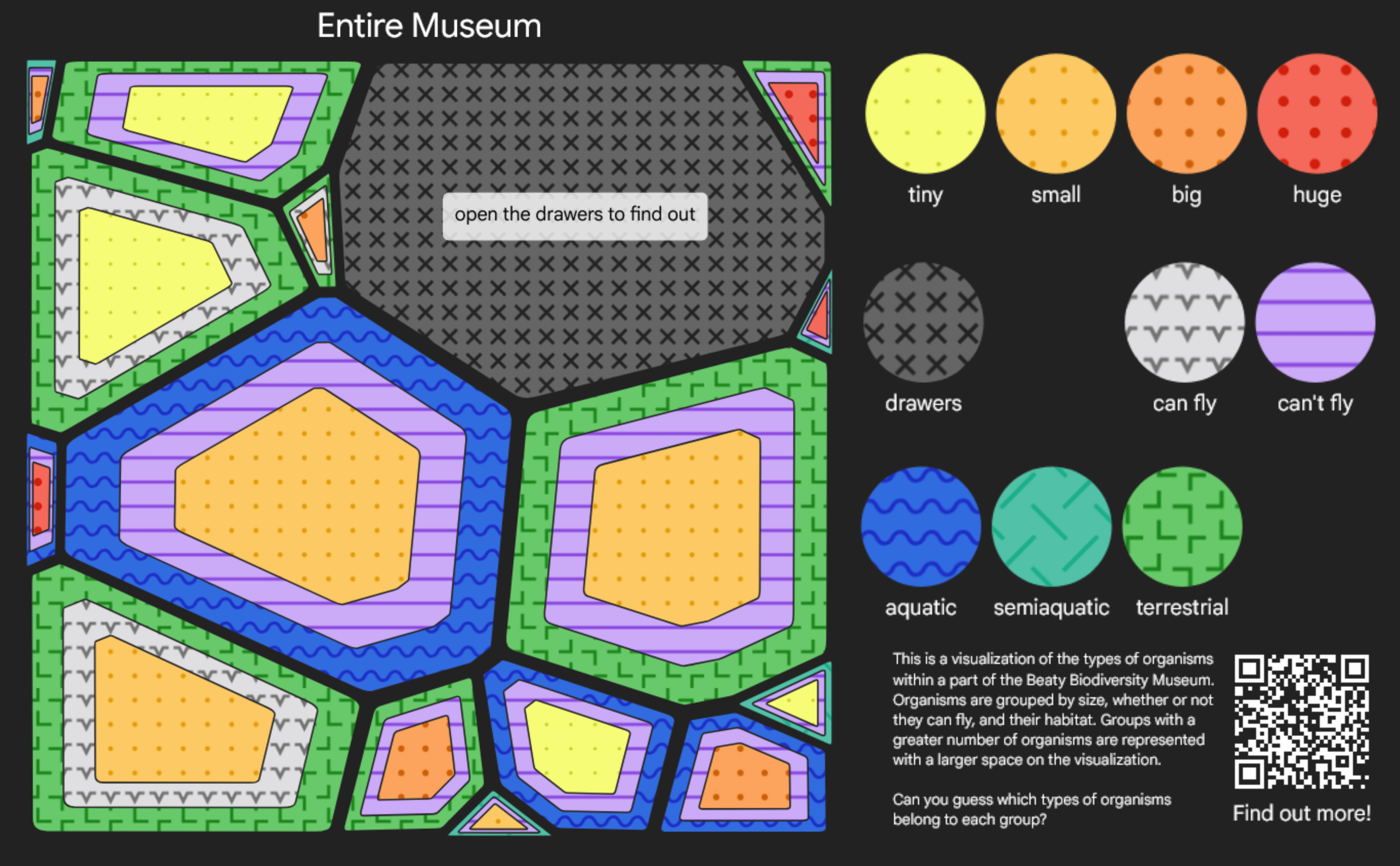}
    \caption{The fingerprint for the entire museum, with an enlarged version of the legend beside it.}
    \label{fig:legend-example}
\end{figure*}

Our goal was to design a curiosity-provoking set of fingerprints that were understandable to museum visitors without domain expertise and which were based on easy-to-collect data. From this goal, we developed a set of requirements:
\begin{itemize}
    \item Dataset requirements:
    \begin{enumerate}[leftmargin=0]
        \renewcommand{\labelenumi}{DR\arabic{enumi}:}
        \item Have a small number of categories
        \item Have interesting diversity amongst the collections
        \item Cross cut the organization of the collections
        \item Be easy for a person to manually collect quickly 
        \item Be easily understandable and relatable
    \end{enumerate}
    \item Visual encoding requirements:
    \begin{enumerate}[leftmargin=0]
        \renewcommand{\labelenumi}{VR\arabic{enumi}:}
        \item Summarize items to provide an overview of a row
        \item Surface interesting curation choices within rows
    \end{enumerate}
\end{itemize}

\begin{figure*}
    \centering
    \includegraphics[width=0.86\linewidth]{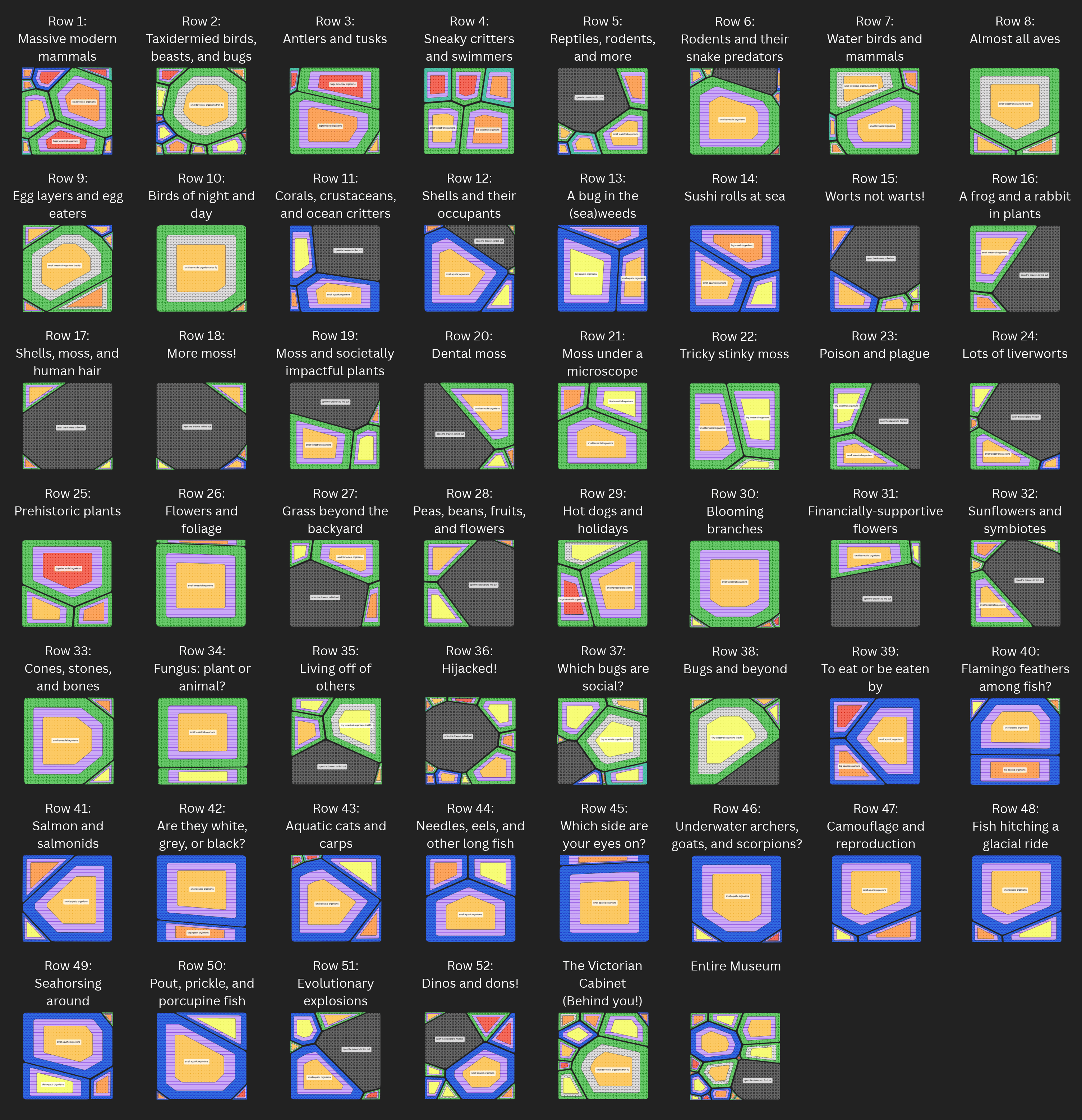}
    \caption{All 54 fingerprint-title pairs.}
    \label{fig:all-fingerprints}
\end{figure*}

We first attempted to categorize items by Linnaean taxonomic terms, since much of the museum labelling focused on taxonomic information. However, these Latin class-species pairs were precise, accurate, and scientific, and therefore clashed with our goals. Further, our attempt at collecting this data revealed that fine-grained taxonomic names for the display collection were much too time-consuming and at times was impossible to discern and record due to database limitations (see above). We then discussed potential ways to categorize and present the display collection with staff members, who suggested alternative ideas such as recording which species were native to the local area or which species humans could eat versus which species eat humans. Unfortunately, information on native species was difficult to quickly and accurately ascertain, and we decided that having a non-domain expert determine which species were edible would be problematic.

After these initial two categorization attempts, we chose to pursue a strictly informal categorization. The final dataset format involves a combination of three categorizations, mostly in informal language. The first categorization is size, divided into tiny, small, big, and huge, all based on human-relatable sizes from smaller than a fingernail to larger than an adult. The second categorization is ability to fly, which is binary. The third categorization is biome, divided into aquatic, semiaquatic, and terrestrial. Notably, these categorizations do not directly correlate to the Linnaean taxonomy or the theory of evolution; organsism with the same traits can be taxonomically classified very differently and can develop those traits through convergent evolution. Each item in the museum is sorted into a group, where a group is a set of items all with the same options selected for each of the three categorizations. We categorized items in drawers separately. This manageable number of combinations of categorizations meets DR1, and their lack of reliance on niche domain knowledge meets DR5. We also wrote titles for each of the rows that either summarize what can be found there or allude to specific interesting items in the row, all of which use wordplay, cheekiness, and alliteration to further deviate from the norm. With this dataset format, the first author was able to manually record over 12000 items on display and write 52 titles in a total of 5 hours (DR4). Manually collecting the data meant that the first author was familiar enough with the collections to also verify that the format had interesting diversity (DR2) and cross cut the standard organization (DR3). Images of the first author's notebook, showing collection methods and efficiency for each of the three data categorization attempts, are available in supplemental materials.

In terms of visual encoding, our first consideration was an UpSet plot \cite{lex2014upset}, which is a popular visual idiom for encoding the number of items at different set intersections. However, we determined that without significant stylization, these plots had a deeply scientific aesthetic, and would not have deviated at all. We then attempted a bubble chart, which is a popular visual idiom for encoding counts of items in different categories. We designed the bubble charts to use an aesthetic metaphor of a Petri dish with bright colours and varying sizes, using colour patterns to show which set of categories each bubble represented. Once again, we felt it was too scientific, and did not deviate enough. See supplemental materials for a screenshot of the Petri bubble chart.

Our final design uses a Voronoi diagram, similar to Involv \cite{horn2009visualizing}, but with significant stylization. The idiom uses a space-filling area encoding with irregular shapes where size is proportional to the number of items in a group. We use three concentric shapes within each shape to show the group that the shape represents. The innermost shape's colour and pattern encode the size of the items in the group, the middle band encodes ability to fly, and the outer band encodes biome. We place textual labels on the largest shapes. We designed this visual encoding, including both the overall Voronoi diagram and the colourful concentric shapes, to follow a visual metaphor of cells under a microscope, as metaphor can elicit curiosity through stylization and subjectivity \cite{lau2007towards}. 

We chose semantically meaningful colours and patterns for the concentric shapes to be evocative and aid visitors in decoding them. For size, which is sequential, we use yellow with small dots for the smallest items to evoke cuteness and red with large dots to evoke danger. For groups of items that can fly, we use grey, like clouds, and a bird shaped pattern, while we use purple and flat lines representing the ground to encode groups that cannot fly. We use a blue wavy pattern for aquatic groups and green with sharp angles representing grass and rocks for terrestrial. We encode semiaquatic groups using a mix of blue and green, resulting in teal, with a mix of wavy lines and corners, resulting in criss-cross non-touching lines. We used dark grey and X's for shapes that represented items in drawers. This stylization further deviates our design from the norm. Figure~\ref{fig:teaser} contains three full posters, and Figure~\ref{fig:legend-example} shows one example fingerprint with an enlarged legend. Figure~\ref{fig:all-fingerprints} contains all fingerprints and titles, showing how change-proportional they are (VR2). The full set of fingerprints are available at: \url{https://marasolen.github.io/beaty-fingerprinting/}

\begin{figure*}
    \centering
    \includegraphics[width=\linewidth]{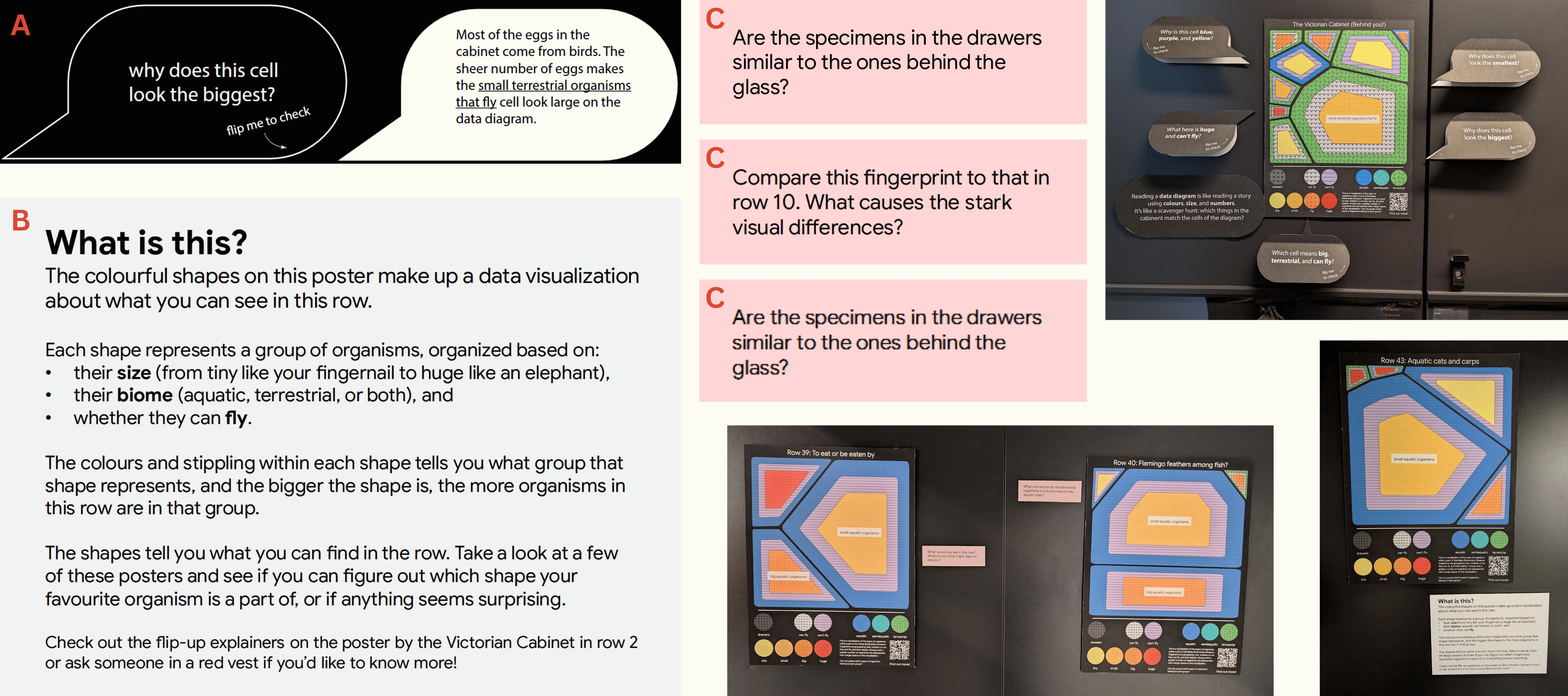}
    \caption{Samples of three types of annotations we developed for the fingerprint posters: explainers (A), descriptors (B), and prompts (C).}
    \label{fig:annotations}
\end{figure*}

\subsection{Surrounding Materials}

We deployed the fingerprints on posters containing the title, visual fingerprint, and legend, as shown in Figure~\ref{fig:teaser}. The legend described what the colours and patterns meant, and included a short explanation of the poster and a QR code linking to the project website, which contained a link to the visitor survey, a link to an explainer, and a link to a page with all of the fingerprints. We used a dark background to match the colour of the cabinets that the posters were on. We used JavaScript and D3.js to generate the SVG files for the posters, which we exported, printed, and assembled into posters with mat board backing and magnets to attach to the cabinets. We placed each poster that described a row of cabinets on the end of that row. We also placed one poster representing the Victorian Cabinet across from that cabinet, and one especially large poster representing the entire museum in one of the rows. 

Based on feedback from museum staff, we also added three types of annotations: explainers, descriptors, and prompts. Explainers are flip-up annotations with questions on the front and answers inside, meant to help visitors understand how to read the fingerprints. We only added explainers to the VC poster, and we added them during the test batch deployment. Descriptors are generic descriptions of the posters and their purpose. They also point visitors to the VC cabinet if they need more support in understanding the posters. We deployed six descriptors beside various row posters as part of phase 2 of deployment. Prompts are small annotations that just contain questions and points to investigate in the posters and their associated rows, and are intended to provide visitors with an entry point to the posters. We created 15 annotations and placed them beside their respective posters during phase 2 of deployment. Figure~\ref{fig:annotations} provides examples of each type of annotation.

\section{Visitor Study}

We evaluated our design with visitors using a survey. See Figure~\ref{fig:visitor-results} for distributions of some of the survey multiple choice question responses. See supplemental materials for the survey questions and the full set of visitor survey responses.

\subsection{Methods}

We recruited survey participants using posters in the museum with QR codes and links. The survey began with a study description, a consent check, and an image of one of the posters. It contained nine multiple choice questions and three text entry questions. The questions covered three broad topics: usage, understanding, and enjoyment. Usage questions asked about whether they noticed the fingerprint posters, how much time they spent on them, how many they looked at, and whether they looked at the VC poster with the explainers. Understanding questions asked respondents to self-report their level of understanding and how difficult they found the posters to understand. Enjoyment questions asked about whether they liked the posters, whether they found them interesting. We compensated respondents with a custom sticker, images of which are available in supplemental materials. The first author analyzed the data. She grouped the multiple choice questions by the three topics and computed summary statistics, then open coded text response questions, merged them based on similarity, and grouped them by topic.

\subsection{Results}

\begin{figure*}
    \centering
    \includegraphics[width=\linewidth]{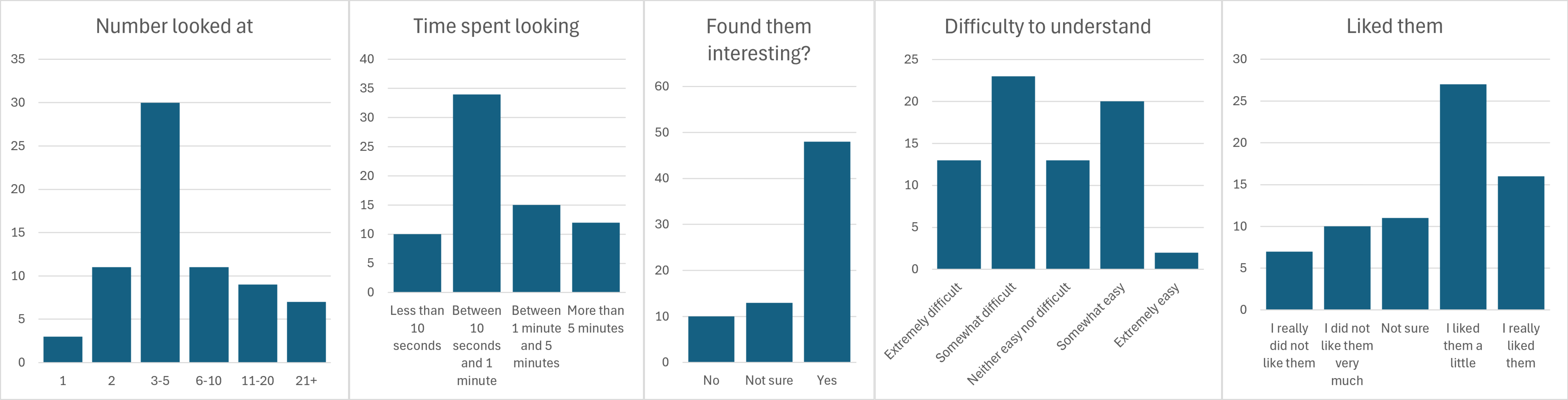}
    \caption{Bar charts showing counts of options selected by visitors in the online visitor survey.}
    \label{fig:visitor-results}
\end{figure*}

Almost all of the 71 survey respondents reported noticing the fingerprint posters, and two thirds of them (47/71) noticed the VC poster. Multiple respondents described the posters as visually interesting and eye catching. Most of the respondents looked at a handful of posters briefly, although some report looking at the majority of the posters and spending an extended period of time doing so. Respondents reported various reasons for why they looked, including looking to see what they even were, to figure out what was in a row, to find parallels between rows, and to choose which rows to look at, with one respondent saying they ``\textit{used them to narrow down [their] interests}.''

Most respondents reported some but not full understanding, and while difficulty to understand differed amongst different individuals, they leaned towards being difficult rather than easy to understand. Some people misunderstood what the fingerprints described, for example thinking they visually represented the physical layout of rooms in the museum, although most respondents who had this misunderstanding reported quickly realizing that that interpretation did not align with the physical reality. More accurate reported understandings of the fingerprints were that they provided a way to group the items, that the size of the shapes represented the quantity of items, and that the fingerprints described the characteristics of the rows. Many respondents described the fingerprints as confusing, saying they needed more information, that they required too much cognitive load and took too long to understand. One respondent said they ``\textit{spent too much time trying to figure out what the shapes mean}'' and another stated that they ``\textit{[don't] think it’s complicated at all but it’s a little confusing at first glance}.''

Of the 60 non-neutral opinions about the fingerprints, nearly three quarters (43/60) were positive. Respondents reported liking the novelty of the designs, with one saying they were ``\textit{curious about this creative method of navigating the museum}.'' Multiple respondents reported liking the aesthetics and colour scheme, with one making this point explicitly: ``\textit{They look really fucking cool :).}''
Some respondents did not like the posters, however, with some disliking the lack of categorization of the items in the drawers and others citing their confusion and lack of understanding as their points of frustration. The lack of categorization of drawer items was not universally disliked, however, as one participant said they ``\textit{wouldn't have known to check if it hadn't been listed in the fingerprint}.''
The majority of the respondents found the fingerprints to be interesting, with some explicitly comparing them to tables or lists. However, some said that they would be more interesting if their purpose was clearer, especially as phase 1 of deployment did not have as many supporting annotations:
\begin{quoting}
    ``\textit{I think there should be more places or signs on how to use them, as I didn’t know row 2 was where to find that, and I would’ve like to understand them better.}''
\end{quoting}
A quarter of the respondents reported finding something interesting using the posters, with some describing general types of organisms that the posters led them to, such as bugs, while others mentioned specific organisms that they found interesting, such as an extinct pigeon, a walrus, and an elk.

Overall, the majority of respondents reported at least partial understanding, stated they liked the fingerprints, and found them interesting. While the visitor response was not universally positive, the fingerprints, despite their deviations for the norm, were successful for the majority of respondents.

\section{Interpreter Reactions}

During the ideation and design stages of the project, we received positive feedback from museum staff. We received buy-in on the idea before beginning any design work, very positive responses once we presented prototypes, and dedication of staff time to design, assemble, and deploy the posters. We received this feedback from various types of staff. We directly discussed the project with education and design managers many times, and a manager forwarded constructive feedback from on-the-floor staff, per our request. This response led us to believe that we were aware of all relevant stakeholder groups: design staff, education staff, and on-the-floor staff. It also led us to believe that all relevant stakeholders were aware of and happy with the project.

Once the full set of posters had been deployed for three weeks in phase 1, enough time for staff to have interacted with the fingerprint posters and visitors, we asked the managers for structured feedback from on-the-floor staff. We developed an online survey similar to the visitor survey, which asked questions about both personal opinions on the fingerprint posters as well as observations on visitor interactions and perceptions. The responses we received from this survey came from specific on-the-floor staff called \textit{interpreters}, who also contribute to museum programming.

The interpreter survey response was overwhelmingly negative, and the fingerprint posters were strongly disliked. The interpreters stated that they struggled to understand the posters, that they were useless because they only describe what is already visible, that the layout did not make sense, and that the titles were inconsistent and relied on too much domain knowledge. They also stated their beliefs about visitor reactions. They said that no or very few visitors liked the posters, that none of the visitors understood them, and that the visitors were uninterested in the posters due to the lack of explanation and a poor alignment with visitor interests. They had had interactions with visitors who had complained about the posters, and had observed visitors who appeared frustrated or confused while looking at the posters. They were also concerned that over fifty posters was causing attention fatigue amongst visitors. They mentioned that they had struggled to explain the fingerprints to visitors and felt they had been put on the spot without any training. Overall, they said that the posters were unsuccessful and that they wanted the posters removed from the museum.

We were surprised by this response from the interpreters, especially in comparison to the more positive responses from the visitors and other staff. We decided to hold a meeting with these staff members to better understand the response. In the meeting, we first described the project, our goals, why we made certain design decisions, and some preliminary visitor and interpreter response data. Finally, we held an open discussion and asked for more feedback and to get their thoughts on the project now that they had more background. It was immediately clear that, from their perspective, the posters had appeared suddenly without their consultation, and that the deviating design did not align with their existing epistemologies, leaving them frustrated. They appreciated our apology for not providing training and explanation earlier in the project, as well as our explanations and consideration of their feedback. Towards the end of the meeting, they seemed to be more positive about the project; they appeared to be more sympathetic to our goals, more understanding of our choices, and interested in supporting the design of improvements to the posters.

One point of discussion during the meeting was the differences between visitor and interpreter responses, and the potential cause of biased sources. One reason that we observed these differences could be bias in terms of who gives what type of feedback. Our visitor responses came from individuals who were liked providing feedback and completing surveys, or who were willing to do so for compensation of a sticker. The interpreter observations came from individuals who were willing to talk or complain to museum staff and individuals who spent significant time looking at posters while appearing visibly frustrated. We do not know how these different groups intersect, or what each intersection thought about the fingerprints. Additionally, surveys have limitations, primarily in that self-reported data may be inaccurate.

However, the intentional deviations from the norm in the fingerprint design appeared to a more significant influence on the interpreters' responses. First of all, the interpreters had not been consulted about the project and the posters, which did not have clear guidance attached to them nor did they follow the design norms in the museum, had not been explained to them or the visitors. We had asked managers for feedback from on-the-floor staff, but it appears that the interpreters had not been asked. This issue was compounded by a difference in goals, with one interpreter survey response providing clear evidence:
\begin{quoting}
    ``\textit{I think the fingerprints would be more of a success if they provided information about the research specimens rather than the display specimens.}''
\end{quoting}
This difference in goals also arose through a difference in epistemology, which heavily impacts opinions on what fits in the museum. A significant portion of the negative reaction came from the deviations from the norm caused by this alternative epistemology, as is clear in one interpreter response that stated that the posters would be better if they were more ``\textit{linear}'' or ``\textit{graph-like}.'' We had previously designed an exhibit for the BBM and had not received any push back, likely because that exhibit was designed without deviating from the norm. Some interpreters explicitly acknowledged their discomfort with the deviations and their epistemological implications during the meeting. 

Following the meeting, the first author created a survey and a collaborative document that the interpreters could use to suggest substantive changes to the designs. In the end, we received only minor change requests, including three title change requests, a request for more description of what the fingerprints are for that led to the descriptors, and a request for prompts to act as entry points to the fingerprints. Two weeks into phase 2 of deployment, after we had made their requested changes, we requested more feedback from the interpreters. We did not receive any responses to this request, however, likely because, as confirmed by managers, the interpreters' concerns have been mostly mitigated. The museum is planning to keep the fingerprints in place for the next five months.

Throughout the project, we observed different levels of enthusiasm from different groups of people. Museum managers were very positive, interpreter feedback was very negative, and the visitor feedback was mixed but majority positive with nuanced opinions. While the visitor feedback is likely most accurate, it also takes the most effort and time to collect. The museum manager feedback was very positive, but it may have been influenced by social desirability effect as we had direct communication and long-term professional relationships with these individuals. Interpreter feedback should provide a balance between these issues, as it is easier to collect at multiple stages and should have lower social desirability effect due to the lack of pre-existing relationship.

We requested feedback from the interpreters three times, albeit not always knowingly. We first requested feedback from them during the test batch deployment by asking museum managers to request and forward feedback without providing any structure, and we received very little response. The second time we requested feedback was three weeks into phase 1 of deployment, and we used a survey and received a very negative response. The third time was during phase 2 of deployment, where we once again used a survey but received no response. All three of these requests had different benefits. The first one happened early which provided the most time for substantial changes to designs, the second one used a more structured format which resulted in more in-depth and useful responses, and the third one happened after the explanation of the project so the respondents better understood the goals and felt included. We believe that, given the many deviations in our design, it would have been more effective to combine the benefits of these stages of interpreter feedback into an early, structured, and informed version. This combination would likely have led to less stakeholder frustration and more actionable feedback.

Our lesson learned from these interactions is that stakeholder consultation is particularly important when creating a design that deviates from the norm and that explicit and direct discussion with a broader-than-usual group of stakeholders may be required.

\section{Discussion}

We discuss the visitor response to the alternative design and the balance between ambiguity and guidance.

\subsection{Visitor Response to Ambiguity}

In our design, we intentionally deviated from the norm of the designs in the BBM. One of the core deviations is the ambiguity in terms of the purpose or intended interpretation of the fingerprints. This ambiguity enabled visitors to find different things; it supported them in looking for items that aligned with their interests and uncovered patterns that they could investigate. However, ambiguity can also trigger frustration. Those who have difficulty understanding or who seek direct information may find little value in spending time to decode something and identify questions for further inquiry.

We observed both of these cases in our survey results. The fingerprints worked for those who understood them, leading to statements like ``\textit{I used them to give me an idea of what I could find in the row}'' and ``\textit{Finding parallels was fun}.''
Many who did not quickly understand disliked the fingerprints, leading to statements like ``\textit{I didn’t like them. They were really confusing}'' and ``\textit{I tried understanding the fingerprints for five minutes but found them extremely confusing and gave up}.''
However, even in cases with clear frustration, respondent statements showed signs of success:
\begin{quoting}
    ``\textit{I can't work out how to map the information from the fingerprint onto the museum exhibits at all. Like... \textbf{Where are the things that can fly?} Is this a map? Is it color coding once we find an animal? I don't even understand what problem it's supposed to be solving.}'' (emphasis by authors)
\end{quoting}
While this respondent reported not understanding the fingerprints at all, their questioning of where the things that can fly are is precisely the type of curiosity we wanted to prompt.

These differences in visitor responses may be due to differences in museum visitor types. Levasseur and Veron's museum visitor typology describes these types through four animals: ants, grasshoppers, fish, and butterflies. They describe ants as individuals who want to look at everything and grasshoppers as individuals who only want to look at specific things; these individuals may find time spent on a fingerprint to be wasted as it only provides an overview of other existing items in the museum that they were already planning to look at and may not be related to specific items of interest, leading to statements like:
\begin{quoting}
    ``\textit{They seemed interesting but also fairly distracting, since I was already stimulated by the exhibits.}''
\end{quoting}
The other two museum visitor types are the fish and butterflies. Fish, who prefer to look at museum exhibits and collections from afar to get an overview, likely benefit the most from the fingerprints, possibly leading to visitor statements such as:
\begin{quoting}
    ``\textit{They were great at putting into perspective how well different groups/characteristics are represented by the collection.}''
\end{quoting}
One visitor said they ``\textit{looked at them to see a visual representation of ‘biodiversity,’}'' indicating that they used the fingerprints as overviews while also relating their informal categorization to a scientific idea.
Butterflies wander to gain an overview of the museum, but then additionally investigate details for particular items that spark their interest. We observed this behaviour in our data through visitor quotes like: 
\begin{quoting}
    ``\textit{I used the fingerprint to take a closer look at particular sections of the cabinets}.''
\end{quoting}

While we find that ambiguity, and more generally deviating design choices, can be beneficial for visualizations, but they should be used carefully, and may only be effective for particular user types.

\subsection{Reducing Ambiguity Frustration with Careful Guidance}

Previous work has studied inefficiencies like ambiguity under various terms, including challenge \cite{hamari2016challenging}, visual difficulties \cite{hullman2011benefitting}, visualizations that intentionally increase time and effort \cite{yang2025making}, and \textit{friction} \cite{cox2016design}. These articles consistently theorize that it is important to design friction carefully, and, if designed well, that it can increase engagement, active processing, comprehension, and memory. However, they also warn that that it can cause frustration and disengagement due to the high usage effort if there is not a significant enough reward.

While we had intentionally designed the fingerprints to have ambiguity in terms of what the intended takeaway was, we observed that a significant amount of the frustration came from other points of friction that we had not intended. Many respondents were confused about what the shapes and layout meant, leading them to spend time attempting to align their understanding of the museum with a misunderstanding of the visualization. Some visitors experienced a clash in expectations; they expected museum displays to provide new information, but the fingerprints summarize other available information. One individual expressed this clash, saying:
\begin{quoting}
    ``\textit{I don’t think they add anything. They’re just categorizing the things that people can already see in a confusing way.}''
\end{quoting}
To avoid this friction, the fingerprints needed clearer explanations on how to read them and clearer goals so visitors know what to do once they understood them. We added the descriptors and prompts in phase 2 of deployment to address these points. Our visitor survey responses from phase 2 of deployment suggest that these additions may have addressed some of these frustrations, as over 80\% (14/17) of them report liking or really liking the fingerprints.

While ambiguity can be beneficial, we echo previous work in that it must be carefully and intentionally designed. As some interpreters mentioned, most museum visitors will not seek to decode and analyze a visualization, much less conduct specific visualization tasks, without specific prompting. Additionally, significant effort without clear value can lead to frustration. Building on this previous work, we suggest that future visualization designs employing ambiguity consider where to provide targeted points of guidance to reduce unintended friction and help people to analyze the visualization in productive ways.

\section{Conclusion}

In this paper, we discuss the design of visual fingerprints, deployed as posters, which intentionally deviated in design from other displays in their environment. While we faced virtually no resistance from management, we faced significant dissatisfaction from on-the-floor staff as well as frustration and confusion from a minority of visitors; other visitors found them appealing. Our reflection on these varying responses led to insights into the process of creating alternative designs. Making such designs warrants discussions with wider groups of stakeholders than when creating more standard designs, but they can be effective when designed well.

\section*{Acknowledgments}

The development of this paper took place at the UBC Point Grey campus in the City of Vancouver, which sit on the traditional, ancestral, unceded territory of the Musqueam, Squamish, and Tsleil-Waututh First Nations. This work was supported in part by NSERC DG RGPIN-2024-06401. This study was approved by the UBC BREB (H26-00676) and we received informed consent from all participants. We thank Ricky Curry, Joe Hilleary, Tia Josephine, Andrew McNutt, Firas Moosvi, Ryan Smith, Matt Oddo, and Oluwakemi Ola for feedback on the ideas and writeup of this work, and the BBM staff and volunteer teams for their support. Individual author contributions are reported in supplemental materials. Supplemental materials are available at: \href{https://github.com/marasolen/visualfingerprints-supplemental}{github.com/marasolen/visualfingerprints-supplemental}

\bibliographystyle{eg-alpha-doi}  
\bibliography{main}

\end{document}